\documentclass[conference, letterpaper]{ieeeconf}
\usepackage[top=0.875in, bottom=0.875in, left=0.75in, right=0.75in]{geometry}

\usepackage{mathtools}
\usepackage{amssymb}
\let\ClassProof\proof
\let\endClassProof\endproof
\let\proof\relax
\let\endproof\relax
\usepackage{amsthm}
\let\proof\ClassProof
\let\endproof\endClassProof

\usepackage{graphicx}
\graphicspath{{./figures/}}
\usepackage{booktabs}
\usepackage{array}
\usepackage{multirow}
\usepackage{arydshln}
\usepackage[caption=false,font=footnotesize]{subfig}

\usepackage{tikz}
\usetikzlibrary{fit,positioning,automata,backgrounds,calc}

\usepackage[T1]{fontenc}
\usepackage[utf8]{inputenc}
\usepackage{xcolor}
\usepackage{siunitx}
\usepackage{balance}
\usepackage{algorithm2e}
\let\labelindent\relax
\usepackage{enumitem}

\usepackage[hypertexnames=false]{hyperref}
\hypersetup{
  colorlinks=true,
  linkcolor=blue,
  urlcolor=cyan,
  citecolor=blue,
}

\DeclareMathOperator*{\argmax}{arg\,max}

\DeclareMathOperator{\diag}{diag}

\usepackage{soul}

\usepackage{stackengine}

\newtheorem{proposition}{Proposition}
\newtheorem{lemma}{Lemma}

\newtheorem{assumption}{\textbf{Assumption}}

\renewcommand{\baselinestretch}{0.98}

\newcommand{\ehat}{\hat{e}}
\newcommand{\uhat}{\hat{u}}

\newcommand{\dhat}{\hat{\delta}}
\newcommand{\ahat}{\hat{\alpha}}
\newcommand{\bhat}{\hat{\beta}}
\newcommand{\thhat}{\hat{\theta}}
\newcommand{\dvec}{\mathbf{d}}
\newcommand{\dvhat}{\hat{\mathbf{d}}}
\newcommand{\etahat}{\hat{\eta}}
\DeclareMathOperator{\Proj}{Proj}

\begin{document}
\newgeometry{top=1in,bottom=0.875in,left=0.75in,right=0.75in}

%---------------------------------------------

\title{\huge Face-Switching Controller for Adaptive Quasi-Static Pushing}

%---------------------------------------------

\author{%
  \authorblockN{Sander De Witte, Guillaume Crevecoeur, and Tom Lefebvre}
  \authorblockA{Department of Electromechanical, Systems and Metal Engineering
    Ghent University, B-9052 Ghent, Belgium\\
    Members of corelab MIRO, Flanders Make, Belgium\\
    {\tt\small \{sander.dewitte, guillaume.crevecoeur, tom.lefebvre\}@ugent.be}}%
}
\maketitle

\begin{abstract}
Controllers for quasi-static pushing assume that the centre of mass (c.o.m.) of the pushed object is known. An unknown load or an asymmetric part breaks that assumption, and an adaptation law is the usual remedy. On a single contact face no such law can recover the c.o.m., for two reasons. The limit-surface constant and the tangential offset enter the motion through one combination only, so the two cannot be told apart. The tangential and normal components of the offset are observable at opposite ends of the lever arm, so no single face reads both. Good tracking is therefore weak evidence of a good c.o.m.\ estimate. We instead adapt the c.o.m.\ displacement as a vector in the body frame. That vector belongs to the object rather than to the face, so the estimate survives a change of contact, and each switch excites the direction the previous face could not. A supervisory layer decides when to switch, triggered when the controller's heading command becomes infeasible. Each switch enriches the excitation, making the c.o.m.\ body vector identifiable across faces. We validate the method on a KUKA KR6 R700-2 pushing a block with a known c.o.m.\ offset, including the switch, the relocation and the resulting identification, and extend it to non-convex L and T sliders without modification.
\end{abstract}

\section{Introduction} \label{sec:introduction}
\begin{figure}[t]
  \centering
  \includegraphics[width=\columnwidth]{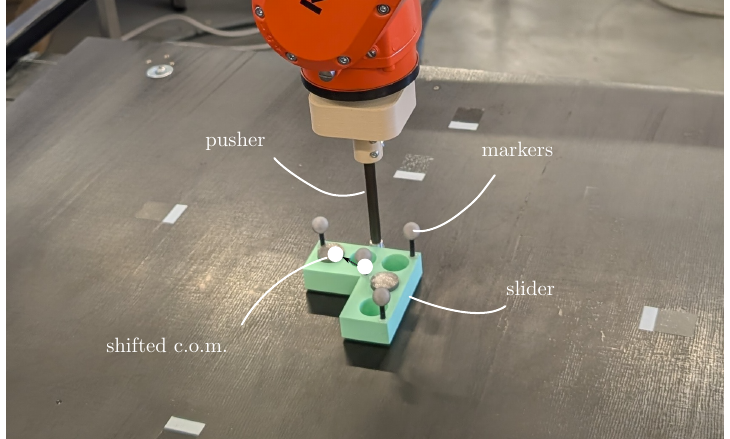}
  \caption{The set-up. A KUKA KR6 R700-2 pushes a slider across a flat board through a single rolling contact, while motion capture reports the slider's pose. Steel slugs displace the c.o.m.\ from the centroid by a known amount, which the controller is never given. The pusher can be lifted and placed against a different face, which is what the supervisory layer of Section~\ref{sec:switch} commands.}
  \label{fig:setup}
\end{figure}

Push an object through a single contact and its response is set by the location of its centre of mass (c.o.m.) relative to that contact. An unknown offset, such as an added load or an asymmetric part, turns a push intended to translate the object into one that rotates it instead (Fig.~\ref{fig:setup}).

Pushing controllers often describe the contact with a quasi-static model, in which friction dominates inertia and the slider's response is captured by a limit surface \cite{mason1986mechanics,goyal1991planar,zhou2018convex}. Under an ellipsoidal limit surface and a sticking contact the pusher--slider system is differentially flat \cite{zhou2019pushing,dewitte2026flatness}, which has enabled systematic nonlinear control and planning in clutter \cite{neve2024trajectory,dewitte2024reactive}. Such models carry parameters that are rarely known exactly. Lefebvre \cite{lefebvre2026adaptive} adapts two of them online with a Slotine--Li law \cite{slotine1991applied}, the limit-surface constant $\alpha$ and the distance $\beta$ from the c.o.m.\ to the contact face.

On a single face the sensitivities to $\alpha$ and to the tangential c.o.m.\ offset are collinear, so only one combination of the two reaches the motion; the component of the offset normal to the face is invisible outright. No choice of gain changes this. We therefore adapt the c.o.m.\ displacement as a vector in the body frame rather than as scalars tied to the face. The vector is invariant across faces, so a change of contact preserves the estimate and excites the direction the previous face could not read. A supervisory layer triggers the switch from the same quantity that tells the controller its commanded turn has become infeasible.

Adjacent problems have been approached differently. Inertial properties have been estimated by treating pushing as a standalone identification problem \cite{hyland2023predicting}, and force feedback enables robust single-point pushing with unknown geometry and mass \cite{heins2024forcepush}. Contact switching is well studied, with stable pushing characterising which pushes preserve contact \cite{lynch1996stable} and hybrid formulations selecting among contact modes by optimisation \cite{hogan2020feedback}. We differ in adapting to a possibly large c.o.m.\ offset online, within the control loop, and in switching contact faces rather than contact modes on a single face.

Every step is validated on a KUKA KR6 R700-2 pushing sliders with known c.o.m.\ offsets, including the switching layer, the relocation after a switch, and what the estimate does once the pusher is on a new face; the same controller drives non-convex L and T sliders without modification. On finite tasks the switched closed loop stays bounded and recovers the single-face guarantees after the last switch~\cite{liberzon2003switching,hespanha1999stability}. One consequence binds the planner: the heading inversion of Section~\ref{sec:adapt} admits a commanded turn only while $|\ehat_r| \le \sqrt{\ahat}$, so curved references must be planned under that radius bound rather than filtered afterwards.

\section{Model, Faces, and the Hybrid Structure}
\subsection{Quasi-static pushing on one face}
We adopt a polygonal slider manipulated through a point contact on face $i$. Its configuration is the c.o.m.\ position $(x,y)$ and the heading $\phi$, and $\varepsilon$ is the eccentricity of the pusher along the face, measured from the projection of the centroid onto that face. With $u \ge 0$ and $v$ the normal and tangential pusher velocities,
\begin{subequations}\label{eq:model}
\begin{align}
\dot{x} &= -\tfrac{\alpha}{\alpha+e^2}\sin(\phi)\,u,\\
\dot{y} &= \phantom{-}\tfrac{\alpha}{\alpha+e^2}\cos(\phi)\,u,\\
\dot{\phi} &= \tfrac{e}{\alpha+e^2}\,u,\\
\dot{\varepsilon} &= v - \beta_i\tfrac{e}{\alpha+e^2}\,u.
\end{align}
\end{subequations}
where $\alpha$ is the limit-surface constant, $\beta_i$ the distance from the c.o.m.\ to face $i$, and $e$ the true lever arm of \eqref{eq:lever}. Here $\phi$ is the direction of travel, the inward normal of the active face, which differs from the slider's body orientation by a known constant per face (Section~\ref{sec:hybrid}).

Note that the heading rate $\dot\phi$ is extremal at $|e| = \sqrt{\alpha}$, and the heading channel is driven only by the lever arm, which makes it the channel through which a c.o.m.\ error acts.

\begin{figure}[t]
  \centering
  \includegraphics[trim=17pt 180pt 70pt 46pt, clip, width=0.90\columnwidth]{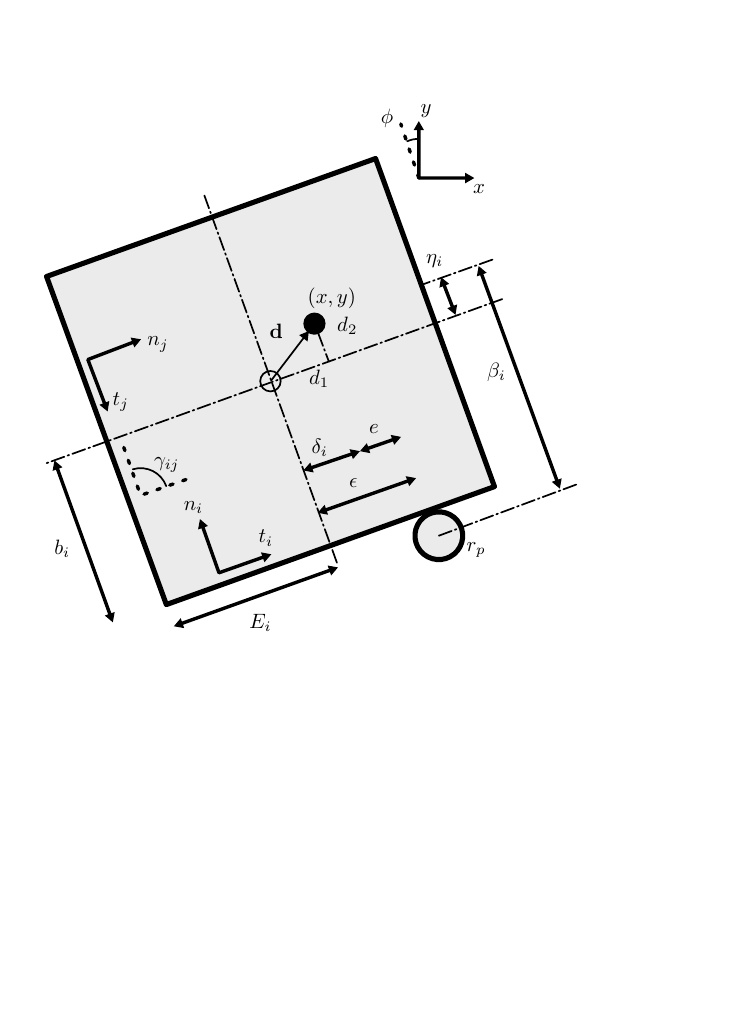}
  \caption{Section notation on a single slider. The body is tilted so that $\phi$, the direction of travel, equals the inward normal of face $i$. Construction lines resolve $\dvec$ on face $i$ (here face $0$) as $(\delta_i, \eta_i)$; on the adjacent face $j$ they swap, which is why the parameter is $\dvec$, not $\delta_i$.}
  \label{fig:model}
\end{figure}

\subsection{The c.o.m.\ as a body-frame vector}
\label{sec:comvec}
Let the c.o.m.\ be displaced from the centroid by $\dvec = (d_1, d_2)^\top$ in a fixed body frame. Face $i$ has known inward normal $n_i$, tangent $t_i$, centroid-to-face distance $b_i$ and half-length $E_i$, and the pusher has radius $r_p$ (Fig.~\ref{fig:model}),
\begin{equation}\label{eq:project}
\delta_i = t_i^\top\dvec,\qquad
\eta_i   = n_i^\top\dvec,\qquad
\beta_i  = b_i + r_p + \eta_i,
\end{equation}
and the true lever arm on face $i$ is
\begin{equation}\label{eq:lever}
e = \varepsilon - \delta_i .
\end{equation}
Both $\delta_i$ and $\eta_i$ are dot products of body-frame vectors, so neither depends on how that frame is chosen. Two reference points are in play, the c.o.m.\ for $(x,y)$ and the centroid for $\varepsilon$, which \eqref{eq:lever} reconciles.

A normal offset $\eta_i$ moves the c.o.m.\ along the line of action of the contact force, so it leaves the moment arm unchanged and enters only through $\beta_i$, while a tangential offset $\delta_i$ shifts the lever arm directly. On a single face $\delta_i$ is thus the only new quantity in the heading channel. By \eqref{eq:project}, $\delta_i$ and $\eta_i$ are projections of $\dvec$ onto face-dependent directions, so the component that enters the heading channel changes with the active face. On a rectangle we align the body axes with the faces, so $\psi_0 = 0$ and $\delta_0 = d_1$, while on the adjacent faces the tangential and normal offsets swap, up to sign.

We parameterise the slider by $\theta = (\alpha, d_1, d_2)$, resulting in three numbers instead of twelve face-local ones for a square slider, and setting $\dvec = 0$ recovers the model of \cite{lefebvre2026adaptive}. In practice $\alpha$ is identified offline and only $\dvec$ is adapted; tracking alone cannot separate $\alpha$ from the tangential offset (Lemma~\ref{lem:oneface}).

\subsection{Hybrid structure}
\label{sec:hybrid}
We formalise multi-face operation as a hybrid system with one mode per contact face, plus a transit mode in which the pusher relocates while the slider is stationary. The flow in mode $i$ is \eqref{eq:model}, with $\delta_i$ and $\beta_i$ from \eqref{eq:project}, under the controller of Section~\ref{sec:adapt}. Guards and the transit dynamics are given in Section~\ref{sec:switch}. For a switch from face $i$ to an adjacent face $j$ with exterior angle $\gamma_{ij}$, the reset map is
\begin{equation}\label{eq:reset}
\begin{aligned}
x^+ &= x^-,\\
y^+ &= y^-,\\
\phi^+ &= \phi^- + \gamma_{ij},\\
\varepsilon^+ &= \varepsilon_{\rm re},\\
\thhat^+ &= \thhat^-.
\end{aligned}
\end{equation}
The body does not move, so its orientation is continuous while the travel direction $\phi$ jumps by $\gamma_{ij}$.

The eccentricity is not carried across modes, because a value computed for the old face has no meaning on the new one, but $\thhat$ is, since the parameter vector belongs to the slider rather than to the face. We place the pusher at the face centre, $\varepsilon_{\rm re} = 0$, which is also close to the best-conditioned point for identifying that face's tangential component, since $\partial_e\dot\phi \propto (\alpha - e^2)/(\alpha+e^2)^2$ peaks at $e = 0$.

\section{Adaptation in body-frame coordinates}
\label{sec:adapt}

\subsection{The controlled output}
\label{sec:output}
Equation \eqref{eq:model} is written for the c.o.m., i.e.\ the quantity we are trying to identify, so its position is not a signal the controller can see. Instead of controlling the c.o.m., we control the centroid $p_m$, which motion capture reports and whose place in the body is known exactly. The tracking error is then built from measured quantities alone, and every dependence on $\dvec$ sits in the model, where the regressor can act on it. Tracking the c.o.m.\ would instead put $\dvhat$ into the error itself, and the update would be driven by its own estimate.

Writing $p_{\rm com} = p_m + R(\phi)(\delta_i,\eta_i)^\top$, with $R(\phi)$ the planar rotation by $\phi$, and differentiating gives the model for the point we control,
\begin{equation}\label{eq:marker}
\dot p_m = \frac{u}{\alpha+e^2}\,R(\phi)
  \begin{pmatrix} \eta_i e \\ \alpha - e\delta_i \end{pmatrix}.
\end{equation}
The along-heading component is $\alpha - e\delta_i$, the across-heading component is $\eta_i e$. A tangential offset only rescales the along-heading term, whereas a normal offset makes the across-heading term nonzero, tilting the velocity off the heading by an angle of order $\eta_i e/\alpha$. For a generic $\dvec$, $\eta_i$ vanishes on at most two faces, so the tilt is present on all the others.

\subsection{Controller}
We use the static feedback near-linearising cascade of \cite[\S III-B]{lefebvre2026adaptive} with its structure unchanged, substituting $\ehat = \varepsilon - \dhat_i$ wherever the lever arm is meant. We refer to \cite{lefebvre2026adaptive} for the derivation and keep its gains, halved to accommodate the curved references at our $10$\,Hz sampling.

Two inversions change with \eqref{eq:marker}. The speed inverts directly, $\uhat_r = (\ahat+\ehat^2)\,r/\sqrt{(\ahat-\ehat\dhat_i)^2+(\etahat_i\ehat)^2}$, with $r$ the magnitude of the desired velocity and $\ahat-\ehat\dhat_i$ floored at $0.1\,\ahat$. The direction is not inverted. Doing so exactly would make $\phi_r$ depend on $\varepsilon$, and hence on $v$, placing the heading reference inside the controller's own algebraic loop, so the residual tilt is left to the position feedback.

The heading loop asks for the lever arm that delivers the commanded heading rate $\omega_r$. By \eqref{eq:model} this is a quadratic, $\omega_r\ehat_r^2 - \uhat_r\ehat_r + \omega_r\ahat = 0$, which has a real solution only when $|\omega_r|/\uhat_r \le 1/(2\sqrt{\ahat})$. Its two roots multiply to $\ahat$, so one of them lies inside $\sqrt{\ahat}$ and the other outside. The controller takes the inner root. It is the branch on which pushing further off centre still turns the slider faster, since $\dot\phi$ peaks at $|e| = \sqrt{\ahat}$, and the one that vanishes as the commanded turn does.

\subsection{The regressor and the update}
Let $\xi = (p_m,\phi,\varepsilon)$ be the tracked state, with dynamics $\dot\xi = f(\xi,\theta)\upsilon$ for $\upsilon = (u,v)$, and let $\tilde\theta = \thhat - \theta$. The regressor uses \eqref{eq:marker} in full, including the across-heading term the controller does not invert. Under the first-order approximation of \cite[Assumption~1]{lefebvre2026adaptive}, the regressor is $F_\upsilon = -\partial_\theta(f\upsilon_r)$, evaluated at $\thhat$. In face-local coordinates $(\alpha,\eta_i,\delta_i)$ its three columns are built from two directions, with $F_\alpha$ and $F_\delta$ sharing one of them,
\begin{equation}\label{eq:cols}
F_\alpha = \tfrac{\uhat_r \ehat}{D^2}\,w,\quad
F_\eta   = \tfrac{\uhat_r\ehat}{D}\,w_\perp,\quad
F_\delta = \tfrac{\uhat_r(\ahat-\ehat^2)}{D^2}\,w,
\end{equation}
where $D = \ahat+\ehat^2$ and, writing $s_\phi = \sin\phi$ and $c_\phi = \cos\phi$,
\begin{equation}\label{eq:wvecs}
w = \begin{bmatrix} \varepsilon s_\phi + \etahat c_\phi \\ \etahat s_\phi - \varepsilon c_\phi \\ 1 \\ -\bhat \end{bmatrix},\qquad
w_\perp = \begin{bmatrix} -c_\phi \\ -s_\phi \\ 0 \\ 1 \end{bmatrix}.
\end{equation}
By \eqref{eq:lever}, $\partial_{\delta_i} = -\partial_e$ at fixed $\varepsilon$, so the sign convention is $F_\delta = +\partial_e(f\upsilon_r)$.

Because \eqref{eq:project} is an exact, constant linear map on each face, the regressor in global coordinates follows by post-multiplication rather than by a new derivation,
\begin{equation}\label{eq:Jmap}
F_{\dvec} = F_\upsilon J_i,\qquad
J_i = \diag\!\left(1,\; \begin{bmatrix}n_i^\top\\ t_i^\top\end{bmatrix}\right),
\end{equation}
so the derivation of the adaptation law in \cite{lefebvre2026adaptive} carries over unchanged. The block $[n_i^\top;t_i^\top]$ is orthogonal, so an isotropic gain on $\dvec$ survives that map, $J_i\Lambda^{-1}J_i^\top = \Lambda^{-1}$, and every face sees the same rates on $(\eta_i,\delta_i)$. An anisotropic gain would swap the normal and tangential rates between adjacent faces and make the law face-dependent. With that choice the update is
\begin{equation}\label{eq:update}
\dot{\thhat} = -\Proj\left\{\Lambda^{-1}F_{\dvec}^\top\tilde\xi\right\},
\qquad \Lambda^{-1} = \diag(\gamma_\alpha,\gamma_d,\gamma_d),
\end{equation}
with $\tilde\xi = (p_m-p_d,\,\phi-\phi_r,\,\varepsilon-\varepsilon_r)$.

The projection operator $\Proj$ keeps $\dvhat$ inside the slider, and one convex projection does so on every face at once because $\dvhat$ is a single body-frame vector. Bounding each $\dhat_i$ separately would not achieve this. Those bounds constrain different projections of the same vector, so they can all hold while no position of the c.o.m.\ satisfies them together.

\section{Supervisory switching}
\label{sec:switch}

The adaptation law of Section~\ref{sec:adapt} vanishes with the tracking error, so what the regressor cannot tell apart binds any estimator driven by the same signal, a composite law~\cite{slotine1991applied} or an offline batch fit included. One face gives it only two independent directions.

\begin{lemma}\label{lem:oneface}
At every state, the columns of~\eqref{eq:cols} satisfy
\[
(\ahat-\ehat^2)\,F_\alpha \;=\; \ehat\, F_\delta,
\qquad
\frac{\|F_\delta\|}{\|F_\eta\|}
 \;=\; \frac{|\ahat-\ehat^2|}{|\ehat|\,D}\,
        \frac{\|w\|}{\|w_\perp\|}.
\]
The second ratio diverges as $\ehat\to 0$ and vanishes at
$|\ehat| = \sqrt{\ahat}$.
\end{lemma}

The first identity fixes a line in the $(\tilde\alpha,\tilde\delta)$ plane along which the motion is blind,
\begin{equation}\label{eq:exchange}
\tilde\delta \;=\; -\,\tilde\alpha\,\frac{\ehat}{\ahat-\ehat^2},
\end{equation}
so $\alpha$ and the tangential offset enter the tracking signal through one combination only and cannot be told apart at any state, whatever the gains. Therefore, $\alpha$ is identified offline (Section~\ref{sec:single}) and $\gamma_\alpha$ is set to $0$ in~\eqref{eq:update}. An error in the offline $\ahat$ then biases $\dhat$ along~\eqref{eq:exchange}, visible only in disagreements between faces. Good tracking is weak evidence of a good c.o.m.\ estimate.

The second identity does the same job for the two components of $\dvec$ within a face. Each is excited where the other is not, the tangential one near a straight push and the normal one near maximal turning, so no lever arm on one face excites both. Neither is unobservable in the strict sense, but a near-straight push drives the normal channel two orders of magnitude below the tangential one, which over one leg is indistinguishable from blind. Section~\ref{sec:hwswitch} measures $4\,\mu$m of motion in $\hat d_2$ where the true value is $5.71$\,mm.

The remedy is a change of face, which rotates the strong channel onto the direction the old face could not see. Perpendicularity is best conditioned but not required, and the binding constraint is face length. In simulation on a square, an equilateral triangle and a regular hexagon of equal area, each turning its own exterior angle, the square recovers the blind component to $0.01$\,mm, the triangle settles with a $6.4$\,mm bias, and the hexagon does not settle at all. The triangle and the hexagon share $|\cos\gamma_{ij}|$, so half-face length ($60.8$ against $24.8$\,mm) is what separates them. Rectilinear sliders such as L- and T-shapes have long perpendicular adjacent faces, which Section~\ref{sec:poly} tests on the robot.

A switch is triggered just before the heading inversion of Section~\ref{sec:adapt} saturates. It loses its real root once the commanded turn exceeds what the face allows, and the controller then clamps the discriminant to zero, giving $|\ehat_r| = \sqrt{\ahat}$. An unreachable turn silently becomes a reduced one, leaving a bounded but persistent heading error, so the monitor must detect the demand before the clamp acts. Define the dimensionless turn-authority demand
\begin{equation}\label{eq:rho}
\rho = \frac{2\sqrt{\ahat}\,|\omega_r|}{\uhat_r},
\end{equation}
which exceeds $1$ exactly when the discriminant is negative, and which is defined and continuous on both sides of that boundary, unlike $\ehat_r$. Together with the face limit, one scalar suffices,
\begin{equation}\label{eq:guard}
g = \max\!\left(\rho-1,\; \frac{|\ehat_r+\dhat_i| - E_i}{E_i}\right)
    > 0 .
\end{equation}
The guard is read over a short lookahead on the reference, so that it fires before the path becomes unfollowable rather than after, and it must hold for a minimum time $\tau_p$. A minimum dwell $\tau_d$ after re-contact serves the guarantee of Section~\ref{sec:stability}, so the earliest admissible switch is at least $\max(\tau_p,\tau_d)$ after re-contact.

The selector picks the face whose inward normal best matches the reference direction. Let $\hat r_r$ be the unit direction of the reference velocity and $\phi_b$ the body orientation. Among the faces adjacent to the current one, choose $i^\star = \argmax_j\, (R(\phi_b)n_j)^\top\hat r_r$, and switch only if its score exceeds the current face's by a margin $\kappa$. The margin acts as hysteresis, and varying $\kappa$ over $[0,0.4]$ never changed the selected face in our runs. During the relocation that follows, the slider is stationary and the reference is frozen, so the tracking error is constant; adaptation is suspended, so the estimate is too.

The reachable heading range extends in discrete steps. A switch changes the travel direction by exactly $\gamma_{ij}$, and any remainder must still be turned within the single-face envelope. A turn halfway between two steps, such as $45^\circ$ on a square, therefore stays unfollowable, and the selector declines it because neither candidate beats the current face by the margin. More faces give finer steps but, at equal area, shorter ones, which is the limit Lemma~\ref{lem:oneface} imposes.

\section{Stability of the switched loop}
\label{sec:stability}

\begin{figure*}[t]
  \centering
  \subfloat[]{\includegraphics[width=0.48\textwidth]{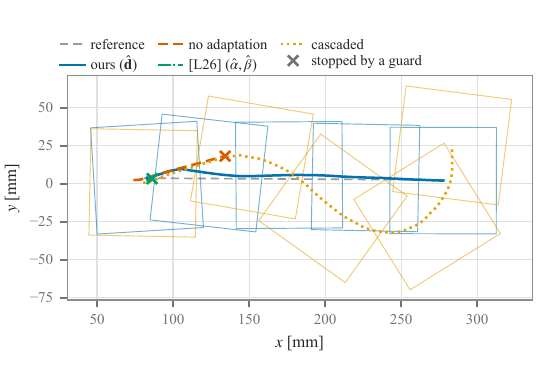}\label{fig:hw_push_straight}}
  \hfill
  \subfloat[]{\includegraphics[width=0.48\textwidth]{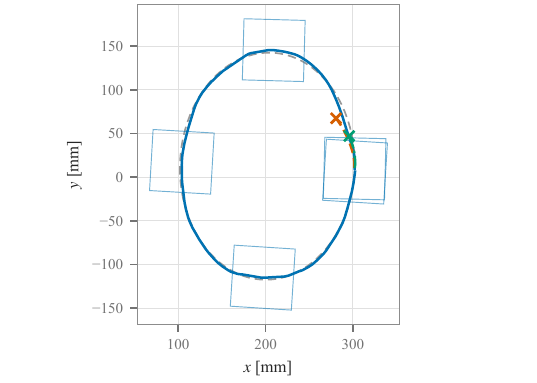}\label{fig:hw_push_ellipse}}
  \caption{Measured paths of the block on the board for the two single-face references of config A: (a)~the straight push and (b)~the $724$\,mm ellipse. The reference is the dashed grey line, and every controller is drawn as one representative repetition, the one whose r.m.s.\ tracking error is the median of its three pushes; the cascaded loop appears in (a)~only. A $\times$ marks the last recorded position of a push that a guard stopped, and the thin squares are the block's $70$\,mm support at five equally spaced instants, which shows its orientation.}
  \label{fig:hw_pushes}
\end{figure*}

\begin{figure}[t]
  \centering
  \includegraphics[width=0.84\columnwidth]{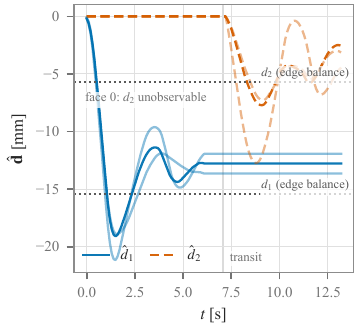}
  \caption{Estimates across one face switch, corner reference, config A, three pushes from $\dvhat(0) = 0$. The grey band is the transit. On face $0$ the tangent is the body $x$-axis, so $\hat d_1$ converges while $\hat d_2$ moves by at most $4\,\mu$m. Only after the switch does $d_2$ enter the tangential channel, and its estimate starts to converge.}
  \label{fig:hw_switch}
\end{figure}

Since $\gamma_\alpha = 0$ and only $\dvec$ is adapted, we take the Lyapunov function of \cite{lefebvre2026adaptive} restricted to the adapted parameters,
\begin{equation}\label{eq:V}
V = \tfrac12\|\tilde\xi\|^2 + \tfrac{1}{2\gamma_d}\|\tilde{\dvec}\|^2,
\qquad \tilde{\dvec} = \dvhat - \dvec .
\end{equation}
The parameter error is continuous at every switch, because $\dvec$ is a single body-frame vector and the reset \eqref{eq:reset} carries $\dvhat$ unchanged. With face-local parameters $\beta_i$ and $\delta_i$ this would fail, since the target would change at a switch and no single candidate of the form \eqref{eq:V} would be available.

Under \cite[Assumption~1]{lefebvre2026adaptive}, with $\alpha$ taken as exact and while the heading inversion is unsaturated, \cite[Lemma~1]{lefebvre2026adaptive} gives $\dot V \le 0$ in each face mode, and the projection in \eqref{eq:update} preserves this. As in Lemma~\ref{lem:oneface}, this bounds the parameter error without driving it to zero. In transit $V$ is constant, and at a switch only the tracking-error term of $V$ can jump.

The jump is bounded. By \eqref{eq:reset}, $p_m$ is continuous and $p_d$ is frozen, so the position error does not jump. The heading error jumps by $\gamma_{ij}$, and $\tilde\varepsilon^+ = -\varepsilon_r^+$ with $|\varepsilon_r^+| \le \bar\varepsilon$, because $\ehat_r$ is clamped and the projection confines $\dvhat$. Using $(a+b)^2 \le 2a^2 + 2b^2$,
\begin{equation}\label{eq:jump}
V^+ \le 2V^- + c, \qquad c = \max_{ij}\gamma_{ij}^2 + \tfrac12\bar\varepsilon^2 .
\end{equation}

Switching is triggered before saturation, but the switch takes a further hold to execute, so each face interval ends with a clamped stretch of bounded length $\tau_s$. There the gate of Section~\ref{sec:switch} freezes $\dvhat$, so the parameter term of $V$ is constant and only the tracking error can grow, at a rate bounded by the commanded speed and the reference rates. Writing $\Delta$ for that growth, \eqref{eq:jump} holds with $c$ replaced by $c + 2\Delta$.

\begin{assumption}\label{ass:finite}
The reference has finite duration $T$, and before each switch the inversion is clamped for at most $\tau_s$, over which the commanded speed and the reference rates are bounded.
\end{assumption}

\begin{proposition}\label{prop:stab}
Under Assumption~\ref{ass:finite}, the loop switches at most $N \le T/\max(\tau_p,\tau_d)$ times and $V(t) \le 2^N(V(0) + c + 2\Delta)$ throughout the task. After the last switch the loop is a single-face adaptive loop, and the guarantees of \cite{lefebvre2026adaptive} apply on the final segment.
\end{proposition}

\begin{proof}
Each switch occurs at least $\max(\tau_p,\tau_d)$ after re-contact and the reference advances only in the face modes, which bounds $N$ and excludes Zeno behaviour. On each face interval $V$ is non-increasing while $g \le 0$ and rises by at most $\Delta$ thereafter, and at each of the $N$ switches \eqref{eq:jump} applies. After the last one the reset leaves $\dvhat$ unchanged.
\end{proof}

\section{Experimental validation}
\label{sec:exp}

\subsection{Set-up}

A KUKA KR6 R700-2 pushes objects across a flat board while an OptiTrack system reports its pose at $120$\,Hz (Fig.~\ref{fig:setup}). The loop runs at $10$\,Hz with four-step horizons streamed to the arm and one loop period of delay, at a push speed of $0.02$\,m/s. Two guards stop a push. The arm's trajectory check refuses any horizon demanding more than $20^\circ$/s at a joint, and the loop aborts when its one-step prediction of $\varepsilon$ leaves $90\,\%$ of the half-face. Gains are half the nominal values of Section~\ref{sec:adapt} except where marked, with $\gamma_d = 3\cdot 10^{-3}$ and, per Lemma~\ref{lem:oneface}, $\gamma_\alpha = 0$. In simulation at a true $5.0$\,mm offset this choice reaches $5.07$\,mm, whereas $\gamma_\alpha = 8\cdot 10^{-5}$ does not settle and $8\cdot 10^{-4}$ converges with the wrong sign.

The c.o.m.\ is displaced by steel slugs. Configs A and B, used for the single-face and single-switch work, have $\dvec = (-15.45,-5.71)$ and $(15.03,3.60)$\,mm. Configs C and D, used for the multi-switch work, have $(7.4,2.3)$ and $(8.4,10.7)$\,mm. These estimates are made by a one-sided edge-balance test, which sets the scale of the offset but is too coarse to score an estimate against. The true $\dvec$ is never given to the controller. We report $93$ pushes in total, three per experiment cell.

\begin{figure*}[t]
  \centering
  \subfloat[]{\includegraphics[scale=0.72]{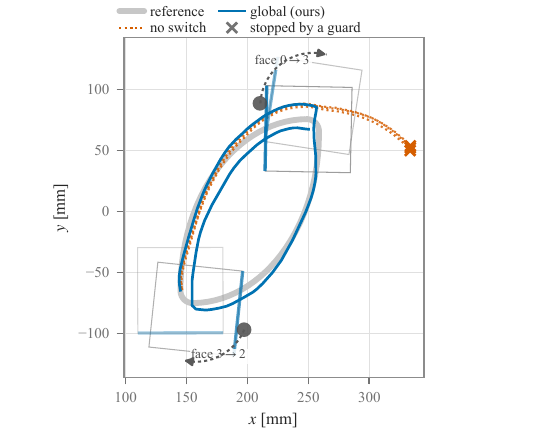}}\hfil
  \subfloat[]{\includegraphics[scale=0.72]{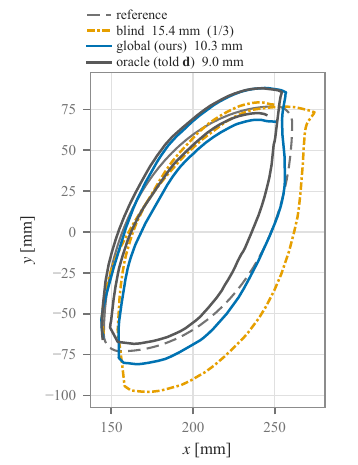}}\hfil
  \subfloat[]{\includegraphics[scale=0.72]{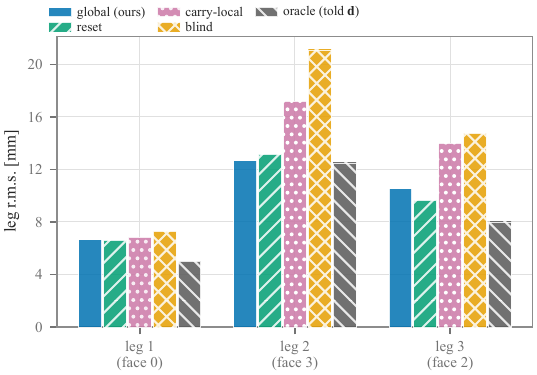}}
  \caption{Multi-face switching on config D, $\dvec = (8.4,10.7)$\,mm. (a)~Measured paths with and without the switching layer. Thin squares show the block at six instants and the dotted arcs the two relocations. (b)~The three laws that differ in what they know about $\dvec$. (c)~R.m.s.\ error per leg.}
  \label{fig:hw_multiswitch}
\end{figure*}

\subsection{Single-face push}
\label{sec:single}

Our controller is compared on config A against four others: our controller without adaptation, the dynamic feedback linearising and the cascaded controllers of \cite{dewitte2026flatness}, and the bulk-parameter controller of \cite{lefebvre2026adaptive}, which is our controller with $\gamma_d = 0$ and $\alpha$, $\beta$ adapted instead. Straight and elliptical reference trajectories are tracked (Fig.~\ref{fig:hw_pushes}). Ours is the only one that completes every run while tracking the reference, to r.m.s.\ $4.46\pm0.53$\,mm on the straight push and $2.15\pm0.08$\,mm on the $724$\,mm ellipse. Without adaptation the loop is stopped by a guard after $2.4$ and $3.3$\,s. The cascaded controller of \cite{dewitte2026flatness} survives the whole straight push but rotates the block by $84^\circ$ while doing so, tracking nothing.

The bulk-parameter controller is the instructive comparison, because in simulation it matches ours. At $\dvec = (5.0,4.0)$\,mm it absorbs the offset by settling at $\ahat = 1.48\,\alpha$ and tracks to r.m.s.\ $3.08$\,mm against our $3.12$\,mm, knowing nothing about the c.o.m. On the hardware, at config A's offset, it never completes the elliptical path at any of the four $\gamma_\alpha$ we swept. More adaptation inflates $\ahat$ further, to $2.18\,\alpha$, and tracks the completed part more tightly, but the heading command becomes more aggressive, so the arm's joint-rate guard refuses it sooner, at $2.1$\,s for $\gamma_\alpha = 8\cdot 10^{-5}$ against $4.0$\,s for $\gamma_\alpha = 0$. Adapting $\beta$ instead does not help, and simulation agrees once run at the hardware's offset, where cancelling the offset needs $3.5$ to $8.7\,\alpha$ and the controller loses contact at every gain. The bulk-parameter controller therefore matches ours only while $|\delta_i|/\sqrt{\alpha}$ is small, $0.15$ in simulation against $0.54$ on the hardware, which is the degeneracy of Lemma~\ref{lem:oneface} made concrete.

The offline $\ahat$ is identified by refitting \eqref{eq:exchange} across single-face references of different mean eccentricity. Two such references on config A give $\delta_1$ estimates that differ by $3.4$\,mm, despite $\delta_1$ being a body constant, and the joint fit recovers $\delta_1 = -15.16 \pm 0.27$\,mm, within one standard error of the $-15.45$\,mm from edge balance. The runs below use $\ahat = 8.17\cdot 10^{-4}$\,m$^2$, the second moment of a uniform support.

\begin{figure*}[t]
  \centering
  \subfloat[]{\includegraphics{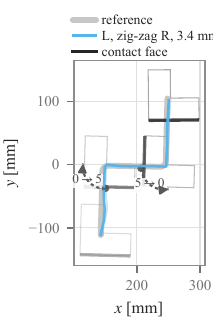}}\hfil
  \subfloat[]{\includegraphics{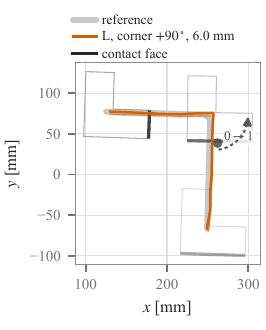}}\hfil
  \subfloat[]{\includegraphics{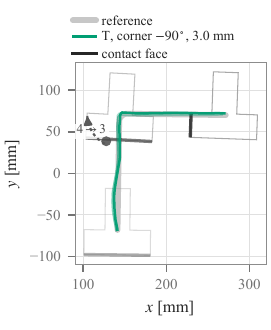}}
  \caption{The switching layer on printed non-convex sliders, one representative push per cell. Thin outlines are the slider at several instants with the contact face drawn thick, and the dotted arcs are the relocations. (a)~The L on a zig-zag, two switches, $0 \to 5 \to 0$. (b)~The L on a single corner in the opposite sense, $0 \to 1$, the switch landing on the L's $34.9$\,mm arm rather than on a full side. (c)~The T on a single corner, $4 \to 3$, from a warm start.}
  \label{fig:hw_poly}
\end{figure*}

\subsection{Face switch}
\label{sec:hwswitch}

The corner reference is two straight legs joined by a turn that exceeds the turning authority of the first face, so following it requires a switch. We run it on config A at half gains and on config B at nominal gains, three pushes each, every run starting from $\dvhat(0) = 0$.

On the first leg the pusher is on face $0$, so $\delta_0 = d_1$, and the push is nearly straight, where $F_\eta$ nearly vanishes. The normal component $d_2$ is therefore all but unexcited. Over the first leg of all six runs $\hat d_2$ moves by at most $4.0\,\mu$m on config A and $10.0\,\mu$m on config B, against edge-balance values of $-5.71$ and $+3.60$\,mm (Fig.~\ref{fig:hw_switch}). Meanwhile $\hat d_1$ converges in every run, so a converged estimate alone does not indicate that the c.o.m.\ has been identified.

All six runs switch exactly once, from face $0$ to face $3$, at the same control period within each configuration. The guard fires on the demand rather than on the resulting error, as the lookahead of Section~\ref{sec:switch} intends, with $\rho$ below $1$ on the straight legs and reaching $8.3$ and $13.3$ at the corner. During the relocation of about $4$\,s the slider moves by $0.81\pm0.11$\,mm, and every run completes the reference, tracking to $5.03\pm1.18$ and $3.82\pm0.55$\,mm. After the switch $d_2$ enters the tangential channel and its estimate starts to converge, reaching $+3.52\pm0.30$\,mm on config B, close to the $+3.60$\,mm edge-balance figure, which is only approximate. Config A reaches only $-3.38\pm0.97$\,mm against the $-5.71$\,mm edge-balance value and is still moving at the end of its $6.1$\,s second leg, having further to travel from a cold start, at the half gains of Section~\ref{sec:single}.

\begin{table}[t]
  \centering
  \caption{Multi-face switching, two $90^\circ$ corners, three pushes per cell. Config C has $\dvec = (7.4,2.3)$\,mm and config D $(8.4,10.7)$\,mm. ``Fin.'' counts runs that completed the reference, and errors are over completed runs only. The per-leg values are the legs before, between and after the two switches. The config-C face-local cell pools six pushes.}
  \label{tab:ms}
  \footnotesize
  \setlength{\tabcolsep}{4pt}
  \begin{tabular}{@{}llrrl@{}}
    \toprule
    Cfg & Estimate at a switch & Fin. & Error [mm] & Per leg [mm] \\
    \midrule
    C & no switching layer        & 0/3 & --             & -- \\
    C & ours, body frame          & 3/3 & $7.57\pm0.15$  & $4.7$ / $10.5$ / $6.3$ \\
    C & face-local carry          & 6/6 & $7.36\pm0.27$  & $4.3$ / $10.2$ / $6.3$ \\
    \midrule
    D & no switching layer        & 0/3 & --             & -- \\
    D & ours, body frame          & 3/3 & $10.26\pm0.22$ & $6.7$ / $12.7$ / $10.5$ \\
    D & reset to zero             & 3/3 & $10.19\pm0.18$ & $6.6$ / $13.1$ / $\phantom{0}9.7$ \\
    D & face-local carry          & 2/3 & $13.39\pm0.51$ & $6.8$ / $17.2$ / $14.0$ \\
    D & no adaptation             & 1/3 & $15.44$        & $7.3$ / $21.1$ / $14.8$ \\
    D & told $\dvec$, no adapt.   & 3/3 & $\phantom{0}9.09\pm0.33$  & $5.0$ / $12.5$ / $\phantom{0}8.0$ \\
    \bottomrule
  \end{tabular}
\end{table}

\subsection{Multi-face switch}
\label{sec:multiswitch}

The reference has three legs and two $90^\circ$ corners, requiring two switches, $0 \to 3 \to 2$. Each corner is filleted at $10$\,mm against the $2\sqrt{\ahat} = 57$\,mm minimum radius that \eqref{eq:rho} allows on one face, so the corners are infeasible on any single face at any offset. We report $30$ pushes on configs C and D in one session.

With the switching layer disabled, no run finished. The six runs were stopped by the arm's joint-velocity check or by the workspace bound, $65$ to $95$\,mm off the path (Fig.~\ref{fig:hw_multiswitch}a). Eccentricity stayed within $8$\,mm, so the pusher held contact and the block left the path. With the layer enabled and $\dvec$ adapted, $17$ of $18$ runs finished across the five cells that differ only in how the estimate is treated at a switch (Table~\ref{tab:ms}). Since the corner radius is the same in both conditions, the completion result does not depend on the offset.

Three treatments are compared (Table~\ref{tab:ms}). Ours carries the body-frame vector unchanged, a reset zeroes it, and a face-local carry relabels the two scalars onto the new face's axes, which is what a controller parameterised by $(\alpha,\beta_i,\delta_i)$ would do. All three track identically before the first switch. After it, at config D the face-local carry loses one run of three and tracks $4.5$ and $3.5$\,mm worse on the two legs that follow a switch, while at config C it stays at parity. A reset, run at D only, is at parity there and finishes every run. The body-frame carry therefore becomes the safe choice once the offset grows, and the reparameterisation shows in the estimate rather than in the tracking. Adaptation itself matters here. Freezing $\dvhat$ at zero loses two runs of three and tracks $21.1$\,mm on the leg after the first switch, while supplying the measured $\dvec$ outright is only $1.2$\,mm better than our estimate over the whole path (Fig.~\ref{fig:hw_multiswitch}b).

On the first leg $\hat d_2$ moves by at most $20\,\mu$m over all six runs at both loadings. It starts to converge only after the first switch, reaching $6.1$\,mm against the $10.7$\,mm edge-balance figure at config D. The tangential estimate on the third leg is still moving when the reference ends, falling from $10.3$ to $4.0$\,mm on a face that reads the same body component as the first leg. The switch therefore excites the blind component, and the disagreement between the two faces is predicted by Lemma~\ref{lem:oneface}, since nothing in a tracking task rewards the excitation that would separate them. Recovering one vector needs a batch fit over the whole switching series, whose stacked regressor the body-frame parameterisation makes full rank. We leave that to future work.

\subsection{Non-rectangular sliders}
\label{sec:poly}

Nothing in Sections~\ref{sec:comvec} to \ref{sec:switch} assumes a rectangle. To test that, we ran the layer on two 3D-printed non-convex sliders, an L and a T (Fig.~\ref{fig:hw_poly}). The L is a $79.8$\,mm square with a $44.9$\,mm notch leaving two $34.9$\,mm arms and six faces. The T has eight. Both have a reflex corner, where $\gamma_{ij}$ is negative, which the selector handles without modification. Steel slugs offset the c.o.m.\ in all three cases, and $\dvec$ is adapted throughout. These are $15$ pushes. All $15$ completed, tracking between $2.93\pm0.56$ and $7.04\pm0.09$\,mm, and the supervisor switched to the predicted face every time.

\section{Conclusion}
The adapted parameter is the c.o.m.\ displacement in the body frame, not a set of face-local scalars. One estimate describes the slider on every face, and a switch excites the component the previous face could not see. On the robot, the switching layer completes $17$ of $18$ runs of a reference infeasible on any single face, and drives non-convex printed sliders without modification.

The controller is a low-level layer that follows a given reference and chooses faces by a local rule. Future work places it beneath a planner that schedules the switches, weighing the heading cost of each against the excitation the next face provides.

\section*{Acknowledgements}
The authors thank Tony Boone for his help and valuable insights with the practical work and set-up.

During the preparation of this work the authors used Claude (Anthropic) in order to improve grammar and readability, and to assist with code implementation. After using this tool, the authors reviewed and edited the content as needed and take full responsibility for the content of the publication.

\bibliographystyle{IEEEtran}
\bibliography{refs}

@inproceedings{lefebvre2026adaptive,
  author    = {Lefebvre, Tom},
  title     = {Adaptive Constrained Control of Quasi-Static Pushing Through a
               Single Point Contact},
  booktitle = {2026 European Control Conference (ECC)},
  pages     = {2666--2671},
  address   = {Reykjav\'{i}k, Iceland},
  year      = {2026},
  publisher = {EUCA},
}

@article{dewitte2026flatness,
  author  = {De Witte, Sander and Lefebvre, Tom and Neve, Thomas and
             Retzler, Andr\'{a}s and Crevecoeur, Guillaume},
  title   = {Differential Flatness of Quasi-Static Slider--Pusher Models for
             Contact-Rich Manipulation Tasks},
  journal = {IEEE Transactions on Control Systems Technology},
  volume  = {34},
  number  = {6},
  pages   = {3255--3269},
  year    = {2026},
}

@inproceedings{neve2024trajectory,
  author    = {Neve, Thomas and De Witte, Sander and Lefebvre, Tom and
               Crevecoeur, Guillaume},
  title     = {Trajectory Planning of Slider-Pushers in Cluttered Environments
               with Automatic Switching},
  booktitle = {2024 European Control Conference (ECC)},
  pages     = {2342--2349},
  year      = {2024},
}

@inproceedings{dewitte2024reactive,
  author    = {De Witte, Sander and Neve, Thomas and Lefebvre, Tom and
               Crevecoeur, Guillaume},
  title     = {Reactive Planning {MPC} of Pusher-Sliders under Obstacle
               Avoidance and Imposed Velocity Profiles},
  booktitle = {2024 10th International Conference on Control, Decision and
               Information Technologies (CoDIT)},
  pages     = {1469--1474},
  year      = {2024},
}

@book{slotine1991applied,
  author    = {Slotine, Jean-Jacques E. and Li, Weiping},
  title     = {Applied Nonlinear Control},
  publisher = {Prentice Hall},
  year      = {1991},
}

@article{goyal1991planar,
  author  = {Goyal, Suresh and Ruina, Andy and Papadopoulos, Jim},
  title   = {Planar Sliding with Dry Friction Part 1. Limit Surface and Moment
             Function},
  journal = {Wear},
  volume  = {143},
  number  = {2},
  pages   = {307--330},
  year    = {1991},
}

@article{mason1986mechanics,
  author  = {Mason, Matthew T.},
  title   = {Mechanics and Planning of Manipulator Pushing Operations},
  journal = {The International Journal of Robotics Research},
  volume  = {5},
  number  = {3},
  pages   = {53--71},
  year    = {1986},
}

@article{zhou2019pushing,
  author  = {Zhou, Jiaji and Hou, Yifan and Mason, Matthew T.},
  title   = {Pushing Revisited: Differential Flatness, Trajectory Planning, and
             Stabilization},
  journal = {The International Journal of Robotics Research},
  volume  = {38},
  number  = {12-13},
  pages   = {1477--1489},
  year    = {2019},
}

@article{zhou2018convex,
  author  = {Zhou, Jiaji and Paolini, Robert and Bagnell, J. Andrew and
             Mason, Matthew T.},
  title   = {A Convex Polynomial Model for Planar Sliding Mechanics: Theory,
             Application, and Experimental Validation},
  journal = {The International Journal of Robotics Research},
  volume  = {37},
  number  = {2-3},
  pages   = {249--265},
  year    = {2018},
}

@article{heins2024forcepush,
  author  = {Heins, Adam and Schoellig, Angela P.},
  title   = {Force Push: Robust Single-Point Pushing with Force Feedback},
  journal = {IEEE Robotics and Automation Letters},
  volume  = {9},
  number  = {8},
  pages   = {6856--6863},
  year    = {2024},
}

@inproceedings{hyland2023predicting,
  author    = {Hyland, David and Xiao, Xuesu and Onal, Cagdas},
  title     = {Predicting Center of Mass by Iterative Pushing},
  booktitle = {IEEE/RSJ International Conference on Intelligent Robots and
               Systems (IROS)},
  year      = {2023},
}

@book{liberzon2003switching,
  author    = {Liberzon, Daniel},
  title     = {Switching in Systems and Control},
  publisher = {Birkh{\"a}user},
  address   = {Boston, MA},
  year      = {2003}
}

@inproceedings{hespanha1999stability,
  author    = {Hespanha, Jo{\~a}o P. and Morse, A. Stephen},
  title     = {Stability of switched systems with average dwell-time},
  booktitle = {Proc. 38th IEEE Conference on Decision and Control},
  pages     = {2655--2660},
  year      = {1999}
}

@article{lynch1996stable,
  author  = {Lynch, Kevin M. and Mason, Matthew T.},
  title   = {Stable pushing: Mechanics, controllability, and planning},
  journal = {The International Journal of Robotics Research},
  volume  = {15},
  number  = {6},
  pages   = {533--556},
  year    = {1996}
}

@incollection{hogan2020feedback,
  author    = {Hogan, Francois R. and Rodriguez, Alberto},
  title     = {Feedback control of the pusher-slider system: A story of hybrid
               and underactuated contact dynamics},
  booktitle = {Algorithmic Foundations of Robotics XII},
  publisher = {Springer},
  pages     = {800--815},
  year      = {2020}
}

\end{document}